\documentclass[
    reprint,
    superscriptaddress,
    amsmath,
    amssymb,
    aps,
    showkeys
]{revtex4-2}

\usepackage[english]{babel}
\usepackage{comment}
\usepackage{tikz}
\usepackage{graphicx}
\usepackage{dcolumn}
\usepackage{bm}

\usepackage{tikz}
\usepackage{pgf}
\usetikzlibrary{arrows, automata}
\usepackage{hyperref}
\usepackage{amsthm}

\usetikzlibrary{fit,positioning}
\hypersetup{
    colorlinks=true,
    linkcolor=black,
    urlcolor=black,
    citecolor=black
}
\usepackage{physics}
\usepackage{quantikz}
\usetikzlibrary{angles,quotes}
\usepackage{mathrsfs}
\usepackage{comment}

\usepackage{xcolor}
\usepackage[normalem]{ulem}

\definecolor{revisionblue}{RGB}{0,70,170}
\definecolor{revisionred}{RGB}{180,40,40}

\usepackage{mlmodern}

\begin{document}

\title{Jastrow States on Graphs: Entanglement, Parent Hamiltonians, and Criticality}

\author{Lucio De Simone}
\email{l.desimone3@student.unisi.it}
\affiliation{DSFTA, University of Siena, Via Roma 56, 53100 Siena, Italy}
\affiliation{INFN Sezione di Perugia, 06123 Perugia, Italy}
\author{Lorenzo Capra}
\affiliation{DSFTA, University of Siena, Via Roma 56, 53100 Siena, Italy}
\affiliation{INFN Sezione di Perugia, 06123 Perugia, Italy}
\author{Roberto Franzosi}
\affiliation{DSFTA, University of Siena, Via Roma 56, 53100 Siena, Italy}
\affiliation{INFN Sezione di Perugia, 06123 Perugia, Italy}


\begin{abstract}
We investigate how the structure of an interaction graph determines the multipartite entanglement of graph-based Jastrow states, whose squared amplitudes reproduce the Boltzmann weights of a classical Ising model on the same graph. Using the Entanglement Distance, we express the entanglement of individual qubits and of arbitrary blocks exactly in terms of classical Ising partition functions on suitably modified graphs. For ferromagnetic correlations, the single-site entanglement is bounded from below by a degree-dependent expression, which is saturated if and only if the vertex does not belong to any cycle. Closed-form results for trees and cactus graphs reveal the roles of vertex degrees, cycle lengths, and graph distances. The block entanglement depends in general also on the interactions internal to the two subsystems, except for bipartitions connected by a single edge. We then construct a broad family of frustration-free Hamiltonians with generally noncommuting interactions for which these states are exact ground states, and we determine their ground-state degeneracy from the rank of the allowed spin-flip processes. On random regular graphs of degree $d\geq3$, the classical ordering transition is reflected in the ground-state entanglement: both the single-site and the two-qubit block Entanglement Distance remain continuous at the critical coupling, while their first derivatives exhibit finite discontinuities, which we determine exactly as functions of the degree. The quantum Fisher information, given by the classical susceptibility, diverges at the critical coupling and certifies extensive multipartite entanglement in the ordered phase. At the same coupling, the gap of the parent Hamiltonian closes, becoming exponentially small in the system size in the ordered phase.
\end{abstract}


\maketitle
\raggedbottom

\section{Introduction}

In a system of interacting qubits, the entanglement
of the state depends not only on the strength of
the couplings, but also on which qubits are coupled.
When the interactions are described by a graph,
this information is contained in the degrees of
the vertices, in the cycles, in the distances
between vertices, and in the global organization
of the network.
Understanding which of these features are visible
in the entanglement, and at which scale, is a
natural question for quantum systems whose
connectivity is not that of a lattice.

For states generated by commuting Ising
interactions acting on an uncorrelated state,
this question has been investigated in a series
of works
\cite{Vesperini2023b,DeSimone2025,DeSimone2025b,
DeSimone2026b,DeSimone2027}.
In this work, we consider states in which a
pairwise Ising structure on the graph is encoded
in the amplitudes of the wave function.
States of this kind are Jastrow wave functions
\cite{Jastrow1955}.
For pairwise Ising correlations on a graph, their
squared amplitudes are the Boltzmann weights of a
classical Ising model on the same graph, while the
state remains a coherent superposition of spin
configurations.
Quantum states built from classical Boltzmann
weights are well known from Rokhsar--Kivelson
Hamiltonians
\cite{RokhsarKivelson1988,Henley2004,
CastelnovoChamonMudryPujol2005}
and from tensor network constructions
\cite{VerstraeteWolfPerezGarciaCirac2006},
and their entanglement entropies have been
studied mainly on regular lattices and across
phase transitions
\cite{CastelnovoChamon2008,StephanEtAl2009,
CastelnovoChamonSherrington2010}.
Quantum states on sparse graphs have also been
investigated with tensor network and belief
propagation methods \cite{SahuSwingle2022}.
More recently, Sasmal and del Campo introduced
Jastrow wave functions on graphs for
distinguishable particles with continuous
variables \cite{SasmalDelCampo2026}.
In that case, the parent Hamiltonian contains a
kinetic term, two-body interactions on the edges,
and three-body interactions on the paths of length
two of the graph, and the graph structure is used
to classify the resulting ground-state solvable
models.
Here, we consider Jastrow states of interacting qubits,
for which the parent Hamiltonians are constructed from
spin-flip operators, and investigate how the graph
structure determines their entanglement properties.

The Jastrow state is a coherent version of the classical Ising model on the same graph.
We quantify entanglement through the Entanglement
Distance (ED)
\cite{Cocchiarella2020,Vesperini2023,Vesperini2024,
DeSimone2026,Capra2026},
for single qubits and for blocks of arbitrary size.
As a consequence, all the quantities entering the ED can be written as ratios of classical partition functions: the
single-site ED requires the partition function of
the graph with the edges incident to the vertex
removed, while the block ED requires a partition
function of two copies of the system, coupled only
along the edges crossing the bipartition, as for the Rényi entropies of Rokhsar--Kivelson states \cite{CastelnovoChamon2008,StephanEtAl2009}.
Questions on entanglement are thus turned into
questions on the classical Ising model on modified
graphs, for which exact tools are available, such
as the expansion over the cycles of a finite graph
and the exact solution of the Ising model on locally
tree-like graphs.

In this way, we show that for ferromagnetic
correlations the single-site ED is bounded from
below by a function of the vertex degree only, and
that the bound is saturated if and only if the
vertex does not belong to any cycle.
On trees and cactus graphs we obtain closed
expressions in terms of degrees, cycle lengths,
and graph distances.
The block entanglement generally depends also on
the edges internal to the subsystems, although this dependence disappears
for bipartitions connected by a single edge.
We then construct a family of frustration-free
Hamiltonians, with generally noncommuting
interactions, for which the Jastrow state is an
exact ground state, and we show that their
ground-state degeneracy is fixed by the rank over
$\mathbb F_2$ of the allowed spin flips.
Finally, on random regular graphs of degree
$d\geq3$, we use the exact solution of the
classical model
\cite{DemboMontanari2010,MontanariMosselSly2012}
to obtain the ground-state entanglement at the
ordering transition.
Both the ED and the two-qubit block ED are
continuous at the critical coupling, while their
first derivatives have finite jumps, which we
compute exactly as functions of $d$ and relate
to the specific heat of the classical model. The quantum Fisher information of the symmetric ground state is given by the classical magnetic susceptibility, and certifies entanglement among a number of qubits that diverges at the critical coupling and is proportional to the system size above it.
Using the relation between the parent Hamiltonian
and a classical single-spin-flip dynamics, we also
show that the same coupling separates a phase in
which the Hamiltonian is gapped from one in which
its gap is exponentially small in the system size.

The paper is organized as follows.
In Sec.~\ref{sec:jastrow_states}, we introduce
graph-based Jastrow states and express their ED
in terms of classical partition functions.
In Sec.~\ref{sec:entanglement_graph_structure}, we
discuss the role of cycles, bridges, and graph
distances, with exact results on trees, cactus
graphs, and open chains.
Section~\ref{sec:jastrow_parent_hamiltonians} is
devoted to the parent Hamiltonians and their
ground-state degeneracy, and
Sec.~\ref{sec:jastrow_criticality} to criticality
on random regular graphs.
We draw our conclusions in
Sec.~\ref{sec:conclusions}.
The derivation of the local correlations on random
regular graphs is reported in
Appendix~\ref{app:regular_correlations}.

\section{Graph-Based Jastrow States}
\label{sec:jastrow_states}

\subsection{Classical Statistical Representation}

Let $G=(V,E)$ be a simple undirected graph with $M=|V|$ vertices, each associated with a qubit, and let $A$ be its adjacency matrix.
The Ising interactions defined by the graph are collected in the operator
\begin{equation}
F_G=
\sum_{(i,j)\in E}\sigma_i^z\sigma_j^z
=
\frac{1}{2}\sum_{i,j=1}^{M}
A_{ij}\sigma_i^z\sigma_j^z.
\label{eq:graph_ising_operator}
\end{equation}
Starting from the uncorrelated state $|+\rangle^{\otimes M}$, with $|+\rangle=(|0\rangle+|1\rangle)/\sqrt{2}$, we consider the normalized Jastrow states
\begin{equation}
|\Psi_G(\gamma)\rangle
=
\frac{1}{\sqrt{\mathcal N_G(\gamma)}}
e^{\gamma F_G/2}|+\rangle^{\otimes M},
\quad \gamma\in\mathbb R,
\label{eq:jastrow_state}
\end{equation}
where $\mathcal N_G(\gamma)$ is the normalization factor.
The real exponential in Eq.~\eqref{eq:jastrow_state} changes the relative amplitudes of the computational-basis configurations: for $\gamma>0$ it favors configurations with aligned spins along the edges, for $\gamma<0$ antialigned ones.

We denote by $\mathbf z=(z_1,\ldots,z_M)$, with $z_i=\pm1$, a configuration of the computational basis, and by $F_G(\mathbf z)=\sum_{(i,j)\in E}z_i z_j$ the corresponding eigenvalue of $F_G$.
The Jastrow state reads
\begin{equation}
|\Psi_G(\gamma)\rangle
=
\frac{1}{\sqrt{Z_G(\gamma)}}
\sum_{\mathbf z}
e^{\gamma F_G(\mathbf z)/2}
|\mathbf z\rangle,
\label{eq:jastrow_partition_representation}
\end{equation}
where
\begin{equation}
Z_G(\gamma)=
\sum_{\mathbf z}
e^{\gamma F_G(\mathbf z)}
\label{eq:classical_partition_function}
\end{equation}
is the partition function of the classical Ising model on $G$, with dimensionless coupling $\gamma$ and no external field, and $\mathcal N_G(\gamma)=2^{-M}Z_G(\gamma)$.
The squared amplitudes are the Boltzmann weights of this model.
Hence, the expectation value of any operator diagonal in the computational basis is a classical thermal average, for instance
\begin{equation}
\langle
\prod_{i\in S}\sigma_i^z
\rangle
=
\frac{1}{Z_G(\gamma)}
\sum_{\mathbf z}
\Big(\prod_{i\in S}z_i\Big)
e^{\gamma F_G(\mathbf z)},
\label{eq:classical_longitudinal_correlations}
\end{equation}
for any $S\subseteq V$, where $\langle\cdot\rangle$ denotes the expectation value in $|\Psi_G(\gamma)\rangle$.
At $\gamma=0$ the state is fully separable.
For a connected graph, the limit $\gamma\to+\infty$ selects the two fully aligned configurations and gives the GHZ state $(|0\rangle^{\otimes M}+|1\rangle^{\otimes M})/\sqrt{2}$.
The entanglement, however, does not depend only on the Boltzmann distribution, but also on the coherences between different configurations.
We now show that these coherences can also be written in terms of classical partition functions.

\subsection{Entanglement from Classical Partition Functions}
\label{subsec:entanglement_partition_functions}
The reduced state of a set of qubits is determined by the expectation values of the Pauli strings supported on it.
Since $\sigma_i^y=i\sigma_i^x\sigma_i^z$, every Pauli string is, up to a phase, the product of an operator that reverses some of the spins and of an operator diagonal in the computational basis.
Diagonal operators give classical averages, as in Eq.~\eqref{eq:classical_longitudinal_correlations}, while the coherences come from the spin reversals.
We therefore start from the pure reversals, which determine the single-site ED and, together with the longitudinal correlations, the ED of blocks of two qubits (Sec.~\ref{subsec:block_entanglement_graph_structure}).
For $S\subseteq V$, let $\sigma_S^x=\prod_{i\in S}\sigma_i^x$ be the operator that reverses all the spins in $S$, and let $\mathbf z^{(S)}$ be the configuration obtained from $\mathbf z$ by this reversal.
The edge cut of $S$ is
\begin{equation}
\delta(S)=
\{(i,j)\in E:i\in S,\ j\notin S\},
\label{eq:edge_cut}
\end{equation}
where each edge is written with its endpoint in $S$ first.
Reversing the spins in $S$ changes the sign of the interactions in $\delta(S)$ and leaves the others unchanged, so that
\begin{equation}
F_G(\mathbf z)+F_G(\mathbf z^{(S)})
=
2\sum_{(i,j)\in E\setminus\delta(S)}
z_i z_j.
\label{eq:spin_flip_energy_identity}
\end{equation}
From Eq.~\eqref{eq:jastrow_partition_representation}, the transverse correlation is
\begin{equation}
\langle\sigma_S^x\rangle
=
\frac{1}{Z_G(\gamma)}
\sum_{\mathbf z}
e^{\frac{\gamma}{2}
[F_G(\mathbf z)+F_G(\mathbf z^{(S)})]},
\end{equation}
and Eq.~\eqref{eq:spin_flip_energy_identity} gives
\begin{equation}
\langle\sigma_S^x\rangle
=
\frac{Z_{G\setminus\delta(S)}(\gamma)}
{Z_G(\gamma)},
\label{eq:jastrow_general_X_correlator}
\end{equation}
where $G\setminus\delta(S)$ is the graph obtained by removing the edges of $\delta(S)$, while keeping all the vertices.
In the same way, for $\sigma_S^y=\prod_{i\in S}\sigma_i^y$ one has $\sigma_S^y=i^{|S|}\sigma_S^x\prod_{i\in S}\sigma_i^z$, and since the amplitudes are real, $\langle\sigma_S^y\rangle=0$ for odd $|S|$, while for even $|S|$ one has $\langle\sigma_S^y\rangle=(-1)^{|S|/2}\langle\sigma_S^x\rangle\langle\prod_{i\in S}z_i\rangle_{G\setminus\delta(S)}$, where the last factor is the classical average on $G\setminus\delta(S)$.
Longitudinal correlations are averages on the original graph, whereas transverse correlations require a modified graph.

We first consider the entanglement between a single qubit and the rest of the system.
For a pure state of $M$ qubits, the Entanglement Distance (ED) \cite{Cocchiarella2020,DeSimone2026,Capra2026} is determined by the local Bloch vectors.
Throughout this work, we use the ED per qubit \cite{DeSimone2025},
\begin{equation}
E(\gamma)=\frac{1}{M}\sum_{i\in V}E_i(\gamma),
\quad
E_i(\gamma)=
1-\sum_{\alpha=x,y,z}
\langle\sigma_i^\alpha\rangle^2.
\label{eq:entanglement_distance}
\end{equation}
The single-site contribution $E_i=2(1-\operatorname{Tr}\rho_i^2)$ measures the entanglement between qubit $i$ and the rest of the system, with $0\leq E_i\leq1$.
With this normalization, $0\leq E\leq1$ independently of the number of vertices, so that graphs of different sizes can be compared and the thermodynamic limit can be taken.
For pure states, $E$ coincides with the Meyer--Wallach measure \cite{MeyerWallach2002,Brennen2003}.

The Jastrow state has real amplitudes and is invariant under the global spin reversal $P_X=\prod_{i\in V}\sigma_i^x$, so that $\langle\sigma_i^y\rangle=\langle\sigma_i^z\rangle=0$ and $E_i(\gamma)=1-\langle\sigma_i^x\rangle^2$.
Setting $S=\{i\}$ in Eq.~\eqref{eq:jastrow_general_X_correlator}, we obtain
\begin{equation}
E_i(\gamma)=
1-
\left[
\frac{Z_{G\setminus\delta(i)}(\gamma)}
{Z_G(\gamma)}
\right]^2,
\label{eq:jastrow_single_site_partition_ED}
\end{equation}
where $\delta(i)\equiv\delta(\{i\})$ is the set of edges incident to $i$.
Only the edges at $i$ are removed, but the ratio of partition functions depends, in general, on the whole graph.

We now consider a bipartition $\mathcal A|\mathcal B$, with $\mathcal A\subset V$, $\mathcal B=V\setminus\mathcal A$, and $m=|\mathcal A|\leq|\mathcal B|$.
Let $\rho_{\mathcal A}(\gamma)$ be the reduced state of $\mathcal A$.
The block Entanglement Distance is the normalized linear entropy
\begin{equation}
\mathcal E_{\mathcal A}(\gamma)
=
\frac{d_{\mathcal A}}{d_{\mathcal A}-1}
\left[
1-\operatorname{Tr}\rho_{\mathcal A}^2(\gamma)
\right],
\label{eq:block_entanglement_distance}
\end{equation}
with $d_{\mathcal A}=2^m$.
Since the global state is pure, $\mathcal E_{\mathcal A}$ measures the entanglement between $\mathcal A$ and $\mathcal B$, and for $\mathcal A=\{i\}$ it reduces to $E_i$.
Writing $\mathbf z=(\mathbf a,\mathbf b)$, where $\mathbf a$ and $\mathbf b$ are the spins in $\mathcal A$ and $\mathcal B$, the matrix elements of the reduced state are
\begin{equation}
\rho_{\mathcal A}(\mathbf a,\mathbf a')
=
\frac{1}{Z_G(\gamma)}
\sum_{\mathbf b}
e^{\frac{\gamma}{2}
[F_G(\mathbf a,\mathbf b)
+F_G(\mathbf a',\mathbf b)]},
\label{eq:jastrow_block_density}
\end{equation}
and the purity $P_{\mathcal A}(\gamma)=\operatorname{Tr}\rho_{\mathcal A}^2(\gamma)$ is
\begin{equation}
P_{\mathcal A}(\gamma)
=
\frac{Z_{\mathcal A}^{(2)}(\gamma)}
{Z_G^2(\gamma)},
\label{eq:jastrow_block_purity}
\end{equation}
with
\begin{align}
Z_{\mathcal A}^{(2)}(\gamma)
={}&
\sum_{\mathbf a,\mathbf a',
\mathbf b,\mathbf b'}
\exp\Bigg\{
\frac{\gamma}{2}\Big[
F_G(\mathbf a,\mathbf b)
\nonumber\\
&+F_G(\mathbf a',\mathbf b)
+F_G(\mathbf a',\mathbf b')
+F_G(\mathbf a,\mathbf b')
\Big]\Bigg\}.
\label{eq:jastrow_swap_partition}
\end{align}
This is the partition function of two copies of the spin system, with interactions that depend on the bipartition.
To see how, we associate with each vertex the pair of spins $\mathbf s_i=(z_i,z_i')$ of the two copies.
An edge inside $\mathcal A$ or inside $\mathcal B$ and an edge of the cut contribute, respectively, the weights
\begin{align}
T_{ij}^{\mathrm{int}}(\mathbf s_i,\mathbf s_j)
&=
e^{\gamma(z_i z_j+z_i'z_j')},
\label{eq:jastrow_replica_internal}
\\
T_{ij}^{\mathrm{cut}}(\mathbf s_i,\mathbf s_j)
&=
e^{\frac{\gamma}{2}
(z_i+z_i')(z_j+z_j')},
\label{eq:jastrow_replica_cut}
\end{align}
so that
\begin{equation}
Z_{\mathcal A}^{(2)}(\gamma)
=
\sum_{\{\mathbf s_i\}}
\prod_{(i,j)\in E\setminus\delta(\mathcal A)}
T_{ij}^{\mathrm{int}}
\prod_{(i,j)\in\delta(\mathcal A)}
T_{ij}^{\mathrm{cut}}.
\label{eq:jastrow_replica_graph}
\end{equation}
The two copies are coupled only along the cut, while each internal edge acts within each copy as in the original model.
The block ED is then
\begin{equation}
\mathcal E_{\mathcal A}(\gamma)
=
\frac{d_{\mathcal A}}{d_{\mathcal A}-1}
\left[
1-
\frac{Z_{\mathcal A}^{(2)}(\gamma)}
{Z_G^2(\gamma)}
\right].
\label{eq:jastrow_block_ED}
\end{equation}
Since $e^{\gamma F_G/2}$ is not unitary, the interactions inside $\mathcal A$ or $\mathcal B$ are not local unitaries and change the spectrum of $\rho_{\mathcal A}$.
Even though the two copies in Eq.~\eqref{eq:jastrow_replica_graph} are coupled only along the cut, the block entanglement cannot be obtained from the cut graph alone.
In the next section, we use Eqs.~\eqref{eq:jastrow_single_site_partition_ED} and~\eqref{eq:jastrow_block_ED} to identify which features of the graph enter the single-site and the block ED.

\section{Entanglement and Graph Structure}
\label{sec:entanglement_graph_structure}

\subsection{Single-Site Entanglement and Cycles}
\label{subsec:single_site_cycle_structure}

We start from the single-site ED and show that it depends on the cycles of the graph.
Using the identity $e^{\gamma z_i z_j}=\cosh\gamma(1+z_i z_j\tanh\gamma)$, the partition function in Eq.~\eqref{eq:classical_partition_function} can be expanded in subsets of the edge set.
The sum over the spins cancels every term in which some vertex appears an odd number of times.
Introducing $t=\tanh\gamma$, we obtain
\begin{equation}
Z_G(\gamma)=
2^M\cosh^{|E|}\gamma\,\Phi_G(t),
\quad
\Phi_G(t)=
\sum_{F\in\mathscr C_G}t^{|F|},
\label{eq:cycle_partition_function}
\end{equation}
where $\mathscr C_G$ is the cycle space of $G$, namely the set of edge subsets $F\subseteq E$ in which every vertex has even degree, including the empty set.

Let $d_i$ be the degree of vertex $i$.
Removing the edges incident to $i$ reduces the number of edges to $|E|-d_i$ and keeps only the even subgraphs that do not touch $i$.
Equation~\eqref{eq:jastrow_single_site_partition_ED} becomes
\begin{equation}
E_i(\gamma)=
1-\operatorname{sech}^{2d_i}\gamma
\left[
\frac{\Phi_{G\setminus\delta(i)}(t)}
{\Phi_G(t)}
\right]^2.
\label{eq:single_site_ED_cycle_space}
\end{equation}
The single-site ED contains two contributions: the degree of the vertex, through the prefactor, and the cycles through the vertex, through the ratio $\Phi_{G\setminus\delta(i)}/\Phi_G$.

For $\gamma>0$ all the terms in $\Phi_G(t)$ are positive.
Every even subgraph of $G\setminus\delta(i)$ is also an even subgraph of $G$, so that $\Phi_{G\setminus\delta(i)}(t)\leq\Phi_G(t)$, with equality if and only if no nonempty even subgraph contains $i$, that is, if $i$ does not belong to any cycle.
We have thus proved the following result.

\medskip
\noindent\textit{Proposition.}
For a graph-based Jastrow state with finite ferromagnetic coupling $\gamma>0$, the single-site ED satisfies
\begin{equation}
E_i(\gamma)\geq
1-\operatorname{sech}^{2d_i}\gamma,
\label{eq:single_site_ED_lower_bound}
\end{equation}
with equality if and only if vertex $i$ does not belong to any cycle of $G$.
\medskip

On a tree $T$, the cycle space contains only the empty set, and the bound is saturated at every vertex:
\begin{equation}
E_i^{(T)}(\gamma)=
1-\operatorname{sech}^{2d_i}\gamma.
\label{eq:jastrow_tree_single_ED}
\end{equation}
This expression holds for both signs of $\gamma$, and also for any vertex that does not belong to a cycle, even if the rest of the graph contains cycles.
Two vertices with the same degree can have different single-site ED if only one of them lies on a cycle, and Eq.~\eqref{eq:single_site_ED_lower_bound} shows that, for $\gamma>0$, cycles can only increase it.

The cycle contribution can be computed exactly on cactus graphs, in which two distinct simple cycles share at most one vertex.
Let $\mathscr C(G)$ be the set of simple cycles of a cactus graph.
Every even subgraph is a union of edge-disjoint simple cycles, so that $\Phi_G(t)=\prod_{C\in\mathscr C(G)}(1+t^{|C|})$.
Removing the edges at $i$ removes exactly the cycles through $i$, and the factors of all the other cycles cancel in Eq.~\eqref{eq:single_site_ED_cycle_space}.
We obtain
\begin{equation}
E_i(\gamma)=
1-
\frac{\operatorname{sech}^{2d_i}\gamma}
{\displaystyle
\prod_{\substack{C\in\mathscr C(G)\\i\in C}}
(1+\tanh^{|C|}\gamma)^2}.
\label{eq:jastrow_cactus_single_ED}
\end{equation}
On a cactus graph, the single-site ED is determined by the degree of the vertex and by the lengths of the cycles through it.
For $\gamma>0$, each cycle increases the ED with respect to the tree value.
For $\gamma<0$, even and odd cycles behave differently, since $\tanh^{|C|}\gamma$ is negative for odd $|C|$: odd cycles are frustrated for antiferromagnetic couplings.

As an example, consider a cycle of length $L$ with an open chain attached to one of its vertices.
Let $u$ be a vertex of the cycle, different from the attachment vertex, and $v$ an internal vertex of the chain.
Both have degree two, but
\begin{equation}
E_u(\gamma)-E_v(\gamma)
=
\operatorname{sech}^{4}\gamma
\left[
1-\frac{1}{(1+\tanh^L\gamma)^2}
\right].
\label{eq:jastrow_cycle_entanglement_difference}
\end{equation}
For $\gamma>0$ the vertex on the cycle is always more entangled than the vertex on the chain, and the difference depends on $L$ but not on the length of the chain.
For $\gamma<0$, the inequality is reversed when $L$ is odd.

\begin{figure}[htbp]
    \centering
    \includegraphics[width=\columnwidth]
    {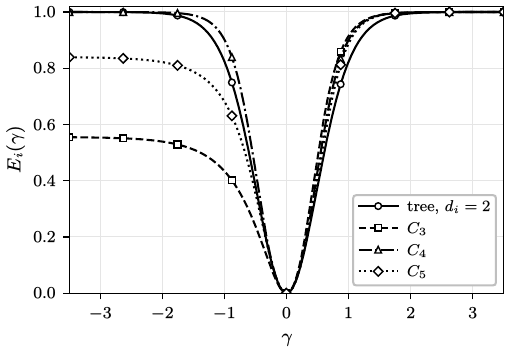}
    \caption{Single-site Entanglement Distance $E_i(\gamma)$ of a degree-two vertex on a tree and on the cycles $C_3$, $C_4$, and $C_5$.
    For $\gamma>0$ the cycles increase the entanglement with respect to the tree.
    For $\gamma<0$ even and odd cycles have different strong-coupling limits.}
    \label{fig:jastrow_cycle_single_site}
\end{figure}

Figure~\ref{fig:jastrow_cycle_single_site} shows this behavior for cycles of different lengths.
In the limit $\gamma\to-\infty$, the single-site ED of a vertex on an even cycle tends to one, while on an odd cycle of length $L$ it tends to $1-4/L^2$.
On an odd cycle, frustration prevents the reduced state of a single qubit from becoming maximally mixed.

\subsection{Block Entanglement and Bridges}
\label{subsec:block_entanglement_graph_structure}

As discussed in Sec.~\ref{subsec:entanglement_partition_functions}, the block ED generally depends both on the cut and on the edges inside the two subsystems.
There are, however, bipartitions for which the internal structure plays no role.

Consider two subgraphs $G_{\mathcal A}$ and $G_{\mathcal B}$ joined by a single edge $(u,v)$, with $u\in\mathcal A$ and $v\in\mathcal B$, so that $(u,v)$ is a bridge of $G$.
Since both subgraphs are invariant under global spin reversal,
\begin{equation}
Z_G(\gamma)=
Z_{G_{\mathcal A}}(\gamma)
Z_{G_{\mathcal B}}(\gamma)
\cosh\gamma.
\label{eq:jastrow_bridge_partition}
\end{equation}
The same symmetry gives the two-copy partition function in Eq.~\eqref{eq:jastrow_replica_graph}: summing over the four spins at the endpoints of the bridge, we find $Z_{\mathcal A}^{(2)}=(1+\cosh^2\gamma)Z_{G_{\mathcal A}}^2Z_{G_{\mathcal B}}^2/2$.
The purity is then $P_{\mathcal A}(\gamma)=(1+\operatorname{sech}^2\gamma)/2$, and
\begin{equation}
\mathcal E_{\mathcal A}(\gamma)=
\frac{d_{\mathcal A}}{2(d_{\mathcal A}-1)}
\tanh^2\gamma.
\label{eq:jastrow_bridge_block_ED}
\end{equation}
Apart from the normalization, the entanglement across a bridge depends only on $\gamma$: arbitrarily large and different subgraphs have the same purity when they are joined by a single edge.

For a general bipartition, the block ED requires the full two-copy partition function.
For a block of two qubits, however, the purity can be written in terms of a few correlation functions.
Let $\mathcal A=\{i,j\}$.
Since the amplitudes are real and the state is invariant under global spin reversal, the reduced state is
\begin{equation}
\rho_{ij}=\frac14\Big[
\mathbb I_4+
\langle\sigma_i^x\rangle\sigma_i^x
+\langle\sigma_j^x\rangle\sigma_j^x+
\sum_{\alpha=x,y,z}
\langle\sigma_i^\alpha
\sigma_j^\alpha\rangle
\sigma_i^\alpha\sigma_j^\alpha
\Big],
\label{eq:jastrow_two_qubit_density}
\end{equation}
and the orthogonality of the Pauli operators gives
\begin{equation}
\mathcal E_{\{i,j\}}(\gamma)=1-\frac13\Big[
\langle\sigma_i^x\rangle^2
+\langle\sigma_j^x\rangle^2+
\sum_{\alpha=x,y,z}
\langle\sigma_i^\alpha
\sigma_j^\alpha\rangle^2
\Big].
\label{eq:jastrow_two_qubit_ED}
\end{equation}
The correlations involving $\sigma^x$ are given by Eq.~\eqref{eq:jastrow_general_X_correlator}, and $\langle\sigma_i^z\sigma_j^z\rangle$ is the two-point function of the classical Ising model on $G$.
The remaining correlation is also simple.
Acting on a configuration, $\sigma_i^y\sigma_j^y$ reverses both spins and multiplies by $-z_iz_j$.
As for $\sigma_i^x\sigma_j^x$, the interactions between $\{i,j\}$ and the rest of the graph cancel in the product of amplitudes, so that $i$ and $j$ become disconnected from the other vertices, while the edge between them, if present, survives.
Hence
\begin{equation}
\langle\sigma_i^y\sigma_j^y\rangle
=
-A_{ij}\tanh\gamma\,
\langle\sigma_i^x\sigma_j^x\rangle,
\label{eq:jastrow_two_qubit_YY}
\end{equation}
and
\begin{align}
\mathcal E_{\{i,j\}}(\gamma)=1-\frac13\Big[
&\langle\sigma_i^x\rangle^2
+\langle\sigma_j^x\rangle^2+(1+A_{ij}t^2)
\langle\sigma_i^x\sigma_j^x\rangle^2
\nonumber\\
&+\langle\sigma_i^z\sigma_j^z\rangle^2
\Big].
\label{eq:jastrow_two_qubit_ED_general}
\end{align}
The two-qubit block ED is determined by three ratios of partition functions and by one classical two-point function.
Through the latter, it depends on the correlation between the two vertices also when they are not adjacent.

Equations~\eqref{eq:jastrow_single_site_partition_ED} and~\eqref{eq:jastrow_two_qubit_ED_general} also show which measurements are needed to access the entanglement.
The single-site ED requires only measurements of $\sigma^x$, and, because of Eq.~\eqref{eq:jastrow_two_qubit_YY}, the two-qubit block ED requires only measurements in the $\sigma^x$ and $\sigma^z$ bases, without full tomography of the reduced state.
Programmable quantum simulators based on Rydberg atom arrays and superconducting processors prepare entangled states on graphs of tunable connectivity and measure them qubit by qubit in either basis \cite{Satzinger2021,Semeghini2021,Ebadi2022}, and single-qubit measurements in different bases are also the starting point of randomized-measurement protocols \cite{Elben2023}.
The Jastrow state is not generated by a unitary evolution, but it can be prepared adiabatically.
It is the unique ground state of the parent Hamiltonian with single-site flips constructed in Sec.~\ref{sec:jastrow_parent_hamiltonians}, which at $\gamma=0$ reduces to $h\sum_{i\in V}(\mathbb I-\sigma_i^x)$, with ground state $|+\rangle^{\otimes M}$, and $\gamma$ can then be increased slowly.
For ferromagnetic couplings below the threshold $(d-1)\tanh\gamma=1$, with $d$ the maximal degree, the gap remains bounded away from zero uniformly in $M$ (Sec.~\ref{subsec:jastrow_spectral_gap}), as required for an efficient adiabatic preparation of states of this kind \cite{GeMolnarCirac2016}.

\subsection{Exact Results on Trees}
\label{subsec:jastrow_tree_entanglement}

On a tree, all the correlations in Eq.~\eqref{eq:jastrow_two_qubit_ED_general} can be computed exactly.
The transverse expectation value is $\langle\sigma_i^x\rangle=\operatorname{sech}^{d_i}\gamma$, and the longitudinal correlation is $\langle\sigma_i^z\sigma_j^z\rangle=\tanh^{\ell_{ij}}\gamma$, where $\ell_{ij}$ is the graph distance between $i$ and $j$.
For the transverse correlation, the edges joining $\{i,j\}$ to the rest of the tree are removed.
Their number is $d_i+d_j-2A_{ij}$, since an edge between $i$ and $j$ does not cross the boundary of the block, and $\langle\sigma_i^x\sigma_j^x\rangle=\operatorname{sech}^{d_i+d_j-2A_{ij}}\gamma$.
With $s=\operatorname{sech}\gamma$, we obtain
\begin{align}
\mathcal E_{\{i,j\}}^{(T)}(\gamma)
=1-\frac13\Big[
&s^{2d_i}+s^{2d_j}
\nonumber\\
&+(1+A_{ij}t^2)
s^{2(d_i+d_j-2A_{ij})}
+t^{2\ell_{ij}}
\Big],
\label{eq:jastrow_tree_two_qubit_ED}
\end{align}
for any pair of vertices of any tree.
The single-site ED on a tree depends only on the degree, while the two-qubit block ED also depends on the distance between the two vertices.
For nonadjacent vertices of given degrees, the block ED increases with their distance, since the longitudinal correlation decreases.

The endpoints of an open chain $P_L$ with $L\geq4$ vertices give a simple but nontrivial example.
Since $d_1=d_L=1$ and $\ell_{1L}=L-1$, Eq.~\eqref{eq:jastrow_tree_two_qubit_ED} gives
\begin{equation}
\mathcal E_{\{1,L\}}(\gamma)=
\frac13\left[
4\tanh^2\gamma
-\tanh^4\gamma
-\tanh^{2(L-1)}\gamma
\right].
\label{eq:jastrow_chain_endpoints_ED}
\end{equation}
Since only the degrees and the distance of the two vertices enter Eq.~\eqref{eq:jastrow_tree_two_qubit_ED}, the same expression holds for any two leaves of a tree at distance $L-1$, independently of the rest of the tree, and the results below apply to all such pairs.
The block ED vanishes at $\gamma=0$, and for $\gamma\to+\infty$, where the state tends to a GHZ state, $\mathcal E_{\{1,L\}}\to2/3$.
This limit is not the maximum.
With $x=\tanh^2\gamma$, the stationarity condition is
\begin{equation}
(L-1)x_*^{L-2}+2x_*=4,
\label{eq:jastrow_chain_optimal_condition}
\end{equation}
which has a unique solution $0<x_*<1$ for every $L\geq4$.
The block ED is therefore maximal at the finite coupling $\gamma_*(L)=\operatorname{arctanh}\sqrt{x_*}$, while the single-site EDs of an endpoint and of an internal vertex, $E_{\mathrm{end}}(\gamma)=\tanh^2\gamma$ and $E_{\mathrm{int}}(\gamma)=1-\operatorname{sech}^4\gamma$, increase monotonically to one for $\gamma\geq0$.

\begin{figure*}[htbp]
    \centering
    \includegraphics[width=\textwidth]
    {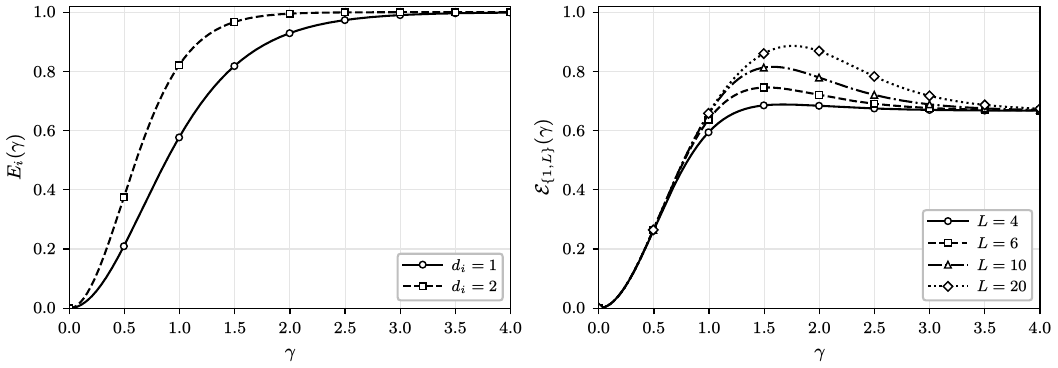}
    \caption{Single-site Entanglement Distance of a vertex of degree $d_i=1$ and $d_i=2$ on a tree (left), and two-qubit block Entanglement Distance of two leaves of a tree at distance $L-1$, such as the endpoints of an open chain $P_L$ (right).
On a tree, the single-site ED depends only on the degree and increases monotonically, while the block ED of two leaves depends only on their distance, has a maximum at finite coupling for $L\geq4$, and tends to $2/3$ for $\gamma\to\infty$.}
    \label{fig:jastrow_chain_endpoints}
\end{figure*}

Figure~\ref{fig:jastrow_chain_endpoints} compares the two behaviors.
The maximum comes from the competition of two effects in the purity: increasing $\gamma$ suppresses the transverse contributions, but it also increases the longitudinal correlation between the endpoints, which brings the block ED back to its GHZ value.

The dependence on $L$ can be found exactly.
At fixed $\gamma>0$, the block ED tends to $\mathcal E_\infty(\gamma)=(4\tanh^2\gamma-\tanh^4\gamma)/3$ as $L\to\infty$, with
\begin{equation}
\mathcal E_\infty(\gamma)
-\mathcal E_{\{1,L\}}(\gamma)
=
\frac13e^{-2(L-1)/\zeta(\gamma)},
\label{eq:jastrow_chain_finite_size_correction}
\end{equation}
where $\zeta(\gamma)=-1/\ln(\tanh\gamma)$ is the correlation length of the classical Ising chain.
If the coupling is instead optimized at each $L$, Eq.~\eqref{eq:jastrow_chain_optimal_condition} gives, for large $L$,
\begin{equation}
\gamma_*(L)\simeq
\frac12\ln\left(
\frac{4L}{\ln(L/2)}
\right),
\label{eq:jastrow_chain_optimal_gamma}
\end{equation}
and the maximum is
\begin{equation}
\mathcal E_{\{1,L\}}(\gamma_*)
\simeq
1-\frac{2}{3L}
\left[
\ln\left(\frac L2\right)+1
\right].
\label{eq:jastrow_chain_maximum_scaling}
\end{equation}
The correction at fixed coupling decays exponentially with $L$, while the maximum approaches one only as $(\ln L)/L$.

For the same reason, the limits of infinite length and strong coupling do not commute:
\begin{equation}
\begin{aligned}
\lim_{L\to\infty}\lim_{\gamma\to+\infty}
\mathcal E_{\{1,L\}}(\gamma)
&=\frac23,\\
\lim_{\gamma\to+\infty}\lim_{L\to\infty}
\mathcal E_{\{1,L\}}(\gamma)
&=1.
\end{aligned}
\label{eq:jastrow_chain_noncommuting_limits}
\end{equation}
In the first case the state is a GHZ state at every finite $L$.
In the second, the longitudinal correlation between the endpoints vanishes before the strong-coupling limit is taken, and the two endpoints end up in a maximally mixed state.
Even without cycles, the distance between vertices thus enters the block entanglement.

\section{Jastrow States as Exact Ground States}
\label{sec:jastrow_parent_hamiltonians}

So far, we have studied the entanglement of Jastrow states without reference to a Hamiltonian.
We now construct a family of spin Hamiltonians for which these states are exact ground states.
The construction is of the frustration-free Rokhsar--Kivelson type \cite{RokhsarKivelson1988,Henley2004,CastelnovoChamonMudryPujol2005}.
The freedom in the choice of the allowed spin flips gives Hamiltonians with different interactions and symmetries, but with the same Jastrow ground state.

\subsection{Parent Hamiltonian Construction}
\label{subsec:jastrow_parent_construction}

For $S\subseteq V$, consider the spin-flip operator $\sigma_S^x$ of Sec.~\ref{subsec:entanglement_partition_functions} and the operator
\begin{equation}
B_S=
\sum_{(i,j)\in\delta(S)}
\sigma_i^z\sigma_j^z,
\label{eq:jastrow_boundary_operator}
\end{equation}
which contains the Ising interactions crossing the boundary of $S$.
Let $\mathscr S$ be a collection of nonempty subsets of $V$, with a positive coefficient $h_S$ for each $S\in\mathscr S$.
We consider the Hamiltonians
\begin{equation}
H_G(\gamma)=
\sum_{S\in\mathscr S}
h_S\left[e^{-\gamma B_S}-\sigma_S^x\right].
\label{eq:jastrow_parent_hamiltonian}
\end{equation}
The graph fixes the diagonal interactions through $B_S$, the collection $\mathscr S$ fixes the allowed spin flips, and the coefficients $h_S$ their energy scales.

Reversing the spins in $S$ changes the sign of the interactions in $\delta(S)$, so that $F_G(\mathbf z^{(S)})=F_G(\mathbf z)-2B_S(\mathbf z)$, where $B_S(\mathbf z)$ is the eigenvalue of $B_S$ on $|\mathbf z\rangle$.
From Eq.~\eqref{eq:jastrow_partition_representation}, it follows that
\begin{equation}
\sigma_S^x|\Psi_G(\gamma)\rangle
=
e^{-\gamma B_S}|\Psi_G(\gamma)\rangle.
\label{eq:jastrow_parent_flip_identity}
\end{equation}
Each term of $H_G(\gamma)$ annihilates the Jastrow state, which is therefore an eigenstate with zero energy for any $\mathscr S$ and any $\{h_S\}$.
To show that it is a ground state, we introduce $Q_S=(I-\sigma_S^x)e^{-\gamma B_S/2}$.
Since $\sigma_S^x B_S\sigma_S^x=-B_S$, one has $Q_S^\dagger Q_S/2=e^{-\gamma B_S}-\sigma_S^x$, and
\begin{equation}
H_G(\gamma)=
\frac12\sum_{S\in\mathscr S}
h_S Q_S^\dagger Q_S
\geq0.
\label{eq:jastrow_parent_positive}
\end{equation}
Together with Eq.~\eqref{eq:jastrow_parent_flip_identity}, this shows that $|\Psi_G(\gamma)\rangle$ is an exact zero-energy ground state, although $H_G(\gamma)$ generally contains noncommuting interactions.

For a given graph and a given $\mathscr S$, the Hamiltonian has $|\mathscr S|$ free positive coefficients besides $\gamma$.
Changing them modifies the excitation spectrum, and changing $\mathscr S$ also modifies the interactions and the symmetries of the Hamiltonian.
Neither change affects the Jastrow state, whose entanglement depends only on $G$ and $\gamma$.
The ground-state space, however, can change, as we now show.

\subsection{Symmetries and Ground-State Degeneracy}
\label{subsec:jastrow_parent_degeneracy}

The Hamiltonian in Eq.~\eqref{eq:jastrow_parent_hamiltonian} is invariant under the global spin reversal $P_X=\prod_{i\in V}\sigma_i^x$.
Other symmetries depend on $\mathscr S$.
For $T\subseteq V$, the parity $P_T=\prod_{i\in T}\sigma_i^z$ commutes with all the diagonal terms and satisfies $P_T\sigma_S^x P_T=(-1)^{|S\cap T|}\sigma_S^x$, so that
\begin{equation}
[H_G(\gamma),P_T]=0
\,\,\Longleftrightarrow\,\,
|S\cap T|\equiv0\pmod{2}
\,\,\forall S\in\mathscr S.
\label{eq:jastrow_parity_condition}
\end{equation}
The conserved parities are fixed by the allowed spin flips alone.

To count them, we associate with each subset $S$ its incidence vector $\mathbf v_S\in\mathbb F_2^M$, whose $i$th component is one if $i\in S$ and zero otherwise, and define
\begin{equation}
W_{\mathscr S}=
\operatorname{span}_{\mathbb F_2}
\{\mathbf v_S:S\in\mathscr S\},
\quad
r=\dim W_{\mathscr S}.
\label{eq:jastrow_flip_space}
\end{equation}
Condition~\eqref{eq:jastrow_parity_condition} reads $\mathbf v_T\in W_{\mathscr S}^{\perp}$, so there are $M-r$ independent conserved parities of this form.
The same vectors describe how the allowed flips connect the configurations.
Writing a configuration as $\mathbf x\in\mathbb F_2^M$, the flip of $S$ acts as $\mathbf x\mapsto\mathbf x+\mathbf v_S$, and the configurations reachable from $\mathbf x$ form the coset $\mathbf x+W_{\mathscr S}$.
The computational basis thus splits into $2^{M-r}$ disconnected sectors of $2^r$ configurations each.

For finite $\gamma$, all the Jastrow amplitudes are strictly positive.
Since $H_G\geq0$, a zero-energy state $|\psi\rangle$ must satisfy $Q_S|\psi\rangle=0$ for every $S\in\mathscr S$, that is, $\psi(\mathbf z^{(S)})=e^{-\gamma B_S(\mathbf z)}\psi(\mathbf z)$.
Within each sector, the ratio between $\psi(\mathbf z)$ and the Jastrow amplitude is therefore constant, and each sector supports exactly one zero-energy state.
This proves the following result.

\medskip
\noindent\textit{Proposition.}
For finite $\gamma$ and positive coefficients $h_S$, the ground-state degeneracy of the Hamiltonian in Eq.~\eqref{eq:jastrow_parent_hamiltonian} is
\begin{equation}
\dim\ker H_G(\gamma)
=
2^{M-r},
\label{eq:jastrow_parent_degeneracy}
\end{equation}
where $r$ is the rank over $\mathbb F_2$ of the incidence vectors of the allowed spin flips.
In particular, the Jastrow ground state is unique if and only if $r=M$.
\medskip

The degeneracy depends neither on $\gamma$ nor on the coefficients $h_S$, as long as $\gamma$ is finite and all $h_S$ are positive, and it is fixed by $\mathscr S$ rather than by the graph.
Let $\Pi_\lambda$ be the projector onto the sector associated with a coset of $W_{\mathscr S}$.
An orthonormal basis of the ground-state space is
\begin{equation}
|\Psi_\lambda(\gamma)\rangle
=
\frac{\Pi_\lambda|\Psi_G(\gamma)\rangle}
{\sqrt{
\langle\Psi_G(\gamma)|
\Pi_\lambda|\Psi_G(\gamma)\rangle
}},
\label{eq:jastrow_sector_ground_states}
\end{equation}
with $\lambda=1,\ldots,2^{M-r}$.
The Jastrow state is a ground state of the whole family, but the sector ground states can have very different entanglement, as the following example shows.

Suppose that only pairs of adjacent vertices can be flipped, $\mathscr S=\{\{i,j\}:(i,j)\in E\}$.
For a connected graph, the corresponding vectors span the even-weight subspace of $\mathbb F_2^M$, so that $r=M-1$.
The ground state is twofold degenerate, and the two sectors are distinguished by the global parity $P_Z=\prod_{i\in V}\sigma_i^z$.
Adding a single-site flip at any vertex raises the rank to $M$ and removes the degeneracy, without changing the Jastrow state.

The two sector ground states are very different from the Jastrow state.
Since $\sigma_i^x$ anticommutes with $P_Z$, it maps one sector into the other, and $\langle\sigma_i^x\rangle=0$ in both.
Moreover, $\langle\sigma_i^y\rangle=0$ because the amplitudes are real, and, for even $M$, each sector is invariant under $P_X$, so that $\langle\sigma_i^z\rangle=0$.
For even $M$, the sector ground states therefore have $E_i=1$ at every vertex and for every $\gamma$, including $\gamma=0$, where they reduce to GHZ states in the $\sigma^x$ basis.
Their single-site ED carries no information about the graph, which is instead contained in the single-site ED of the symmetric Jastrow state, Eq.~\eqref{eq:jastrow_single_site_partition_ED}.
When the ground state is degenerate, the entanglement of the ground-state space is thus not fixed by the graph alone.

As an explicit example, consider a cycle $C_M$, with $M\geq5$, and a common coefficient $h>0$ for the nearest-neighbor pair flips.
For $S=\{i,i+1\}$, the boundary operator is $B_S=\sigma_{i-1}^z\sigma_i^z+\sigma_{i+1}^z\sigma_{i+2}^z$.
Expanding the exponentials in Eq.~\eqref{eq:jastrow_parent_hamiltonian} and dropping an additive constant, we obtain
\begin{align}
H_{C_M}(\gamma)=h\Big[
&-\sinh(2\gamma)
\sum_i\sigma_i^z\sigma_{i+1}^z
\nonumber\\
&+\sinh^2\gamma
\sum_i
\sigma_{i-1}^z\sigma_i^z
\sigma_{i+1}^z\sigma_{i+2}^z
\nonumber\\
&-\sum_i\sigma_i^x\sigma_{i+1}^x
\Big],
\label{eq:jastrow_cycle_pair_hamiltonian}
\end{align}
with periodic boundary conditions.
The Hamiltonian contains noncommuting two-spin and four-spin interactions, whose coefficients are fixed by the requirement that the Jastrow state be a ground state, and its two ground states are those of the even and odd sectors of $P_Z$.
The degeneracy is removed by adding a single-site flip at vertex $1$, which, up to an additive constant, gives the term
\begin{align}
H_{\mathrm{add}}=g\Big[
&-\frac12\sinh(2\gamma)
\left(
\sigma_M^z\sigma_1^z+
\sigma_1^z\sigma_2^z
\right)
\nonumber\\
&+\sinh^2\gamma\,\sigma_M^z\sigma_2^z
-\sigma_1^x
\Big],
\label{eq:jastrow_cycle_additional_term}
\end{align}
with $g>0$.
This term breaks the conservation of $P_Z$, and the Jastrow state becomes the unique ground state.
The two Hamiltonians have different symmetries and degeneracies, but the same Jastrow ground state.

The results of the previous sections are therefore exact ground-state properties of interacting spin Hamiltonians.
In the next section, we use this to study how the connectivity of the graph affects the ground-state entanglement at a phase transition.

\section{Criticality on Random Regular Graphs}
\label{sec:jastrow_criticality}

Through the parent Hamiltonians, the critical behavior of the classical Ising model becomes a property of quantum ground states.
We now study how the connectivity of the graph enters the ground-state entanglement at the transition.
We consider random regular graphs, in which the degree of the vertices can be varied without introducing a spatial geometry, and the classical model can be solved exactly in the thermodynamic limit.

\subsection{Local Correlations in the Thermodynamic Limit}
\label{subsec:jastrow_thermodynamic_limit}

Let $G_M$ be a random $d$-regular graph with $M$ vertices, and consider the limit $M\to\infty$ at fixed degree $d\geq2$.
We restrict to ferromagnetic couplings, $\gamma\geq0$, and to the parent Hamiltonian with all single-site flips and a common coefficient $h>0$, which is closely related to the classical-to-quantum mapping of Ref.~\cite{SommaBatistaOrtiz2007}.
With $c=\cosh\gamma$ and $s=\sinh\gamma$,
\begin{equation}
H_{G_M}(\gamma)=
h\sum_{i\in V}
\bigg[
\prod_{j\in N(i)}
\left(c-s\sigma_i^z\sigma_j^z\right)
-\sigma_i^x
\bigg],
\label{eq:jastrow_regular_hamiltonian}
\end{equation}
where $N(i)$ is the set of neighbors of $i$.
The single-site flips span $\mathbb F_2^M$, so that the Jastrow state is the unique ground state for every finite graph and finite $\gamma$.
The interactions depend on $d$.
For $d=3$, up to an additive constant,
\begin{align}
H_{G_M}(\gamma)=h\Big[
&-\sum_i\sigma_i^x
-2c^2s\sum_{(i,j)\in E}
\sigma_i^z\sigma_j^z
\nonumber\\
&+cs^2\sum_i
\sum_{\substack{j<k\\j,k\in N(i)}}
\sigma_j^z\sigma_k^z
\nonumber\\
&-s^3\sum_i\sigma_i^z
\prod_{j\in N(i)}\sigma_j^z
\Big],
\label{eq:jastrow_cubic_hamiltonian}
\end{align}
which contains a transverse field and two- and four-spin interactions, with coefficients fixed by $\gamma$.

In the thermodynamic limit, the neighborhood of a typical vertex of a random regular graph is a tree up to distances that grow with $M$, and the local properties of the ferromagnetic Ising model are those of the infinite $d$-regular tree, as described
by the Bethe--Peierls approach, also known as the cavity
method in the context of random graphs
\cite{DemboMontanari2010,MontanariMosselSly2012,GerschenfeldMontanari2007}.
These properties are determined by a single quantity: the magnetization $\tilde m$ of a vertex $j$ in the graph from which one of its neighbors has been removed, within one of the two phases of the classical model ($\tilde m=0$ in the disordered phase).
If $j$ is removed in turn, its other $d-1$ neighbors are far apart, so that their spins are independent, and each of them has magnetization $\tilde m$, since it has lost one neighbor.
Summing over these spins with $e^{\gamma z_jz_k}=\cosh\gamma\,(1+tz_jz_k)$, where $t=\tanh\gamma$, gives a distribution of $z_j$ proportional to $(1+t\tilde m z_j)^{d-1}$.
Introducing $\xi$ through $\tanh\xi=t\tilde m$, this distribution is proportional to $e^{(d-1)\xi z_j}$, and the consistency condition $\tilde m=\tanh[(d-1)\xi]$ gives
\begin{equation}
\tanh\xi=
t\tanh[(d-1)\xi].
\label{eq:jastrow_regular_effective_field}
\end{equation}
For $d=2$, the only solution at finite coupling is $\xi=0$, as expected for the one-dimensional Ising model.
For $d\geq3$, a nonzero solution appears at
\begin{equation}
\gamma_c(d)=
\operatorname{arctanh}\left(\frac{1}{d-1}\right).
\label{eq:jastrow_regular_critical_point}
\end{equation}
For $\gamma\leq\gamma_c$ the physical solution is $\xi=0$, while for $\gamma>\gamma_c$ the two solutions $\pm\xi$ describe the two ordered phases.

In a finite system, the Jastrow ground state is invariant under global spin reversal and $\langle\sigma_i^z\rangle=0$.
In the thermodynamic limit, the local marginals of the classical measure converge to the symmetric mixture of the two extremal Gibbs measures \cite{MontanariMosselSly2012}, in which $\langle\sigma_i^z\rangle_\pm=\pm\tanh(d\xi)$.
We keep the symmetric state, that is, we take the limit of the finite-size Jastrow ground states without selecting one of the ordered phases.
By Eq.~\eqref{eq:jastrow_parent_flip_identity}, the transverse correlations are expectation values of diagonal operators,
\begin{equation}
\langle\sigma_S^x\rangle
=
\langle e^{-\gamma B_S}\rangle,
\label{eq:jastrow_transverse_classical_average}
\end{equation}
with $B_S$ the boundary operator in Eq.~\eqref{eq:jastrow_boundary_operator}, and hence classical thermal averages on $G_M$, by Eq.~\eqref{eq:classical_longitudinal_correlations}.
For a finite set $S$, they only require the local Gibbs measure around $S$.
For a typical vertex $i$ and a typical edge $(i,j)$, we obtain (see Appendix~\ref{app:regular_correlations})
\begin{align}
\langle\sigma_i^x\rangle
&=
\frac{
\operatorname{sech}^{d}\gamma\,
\cosh^{d}\xi
}{
\cosh(d\xi)
},
\nonumber\\[2mm]
\langle\sigma_i^x\sigma_j^x\rangle
&=
\frac{
\operatorname{sech}^{2(d-1)}\gamma\,
\cosh^{2(d-1)}\xi
}{
\cosh^2[(d-1)\xi]
+t\sinh^2[(d-1)\xi]
},
\nonumber\\[2mm]
\langle\sigma_i^z\sigma_j^z\rangle
&=
\frac{
t\cosh^2[(d-1)\xi]
+\sinh^2[(d-1)\xi]
}{
\cosh^2[(d-1)\xi]
+t\sinh^2[(d-1)\xi]
}.
\label{eq:jastrow_regular_correlations}
\end{align}

Since all vertices have the same local environment in the limit, the ED in Eq.~\eqref{eq:entanglement_distance} coincides with the single-site ED of a typical vertex, and we denote by $\mathcal E^{(2)}$ the two-qubit block ED of a typical edge.
Using Eq.~\eqref{eq:jastrow_two_qubit_YY},
\begin{equation}
\begin{aligned}
E(\gamma)&=1-\langle\sigma_i^x\rangle^2,\\
\mathcal E^{(2)}(\gamma)
&=1-\frac13
\Big[
2\langle\sigma_i^x\rangle^2
+(1+t^2)\langle\sigma_i^x\sigma_j^x\rangle^2
+\langle\sigma_i^z\sigma_j^z\rangle^2
\Big].
\end{aligned}
\label{eq:jastrow_regular_ED}
\end{equation}
Both depend only on $d$ and $\gamma$, and not on $h$.
Here the normalization of the ED per qubit is essential: $E$ is a well-defined function of $\gamma$ in the thermodynamic limit.

In the disordered phase, $\xi=0$, and $\langle\sigma_i^x\rangle=(1-t^2)^{d/2}$, $\langle\sigma_i^x\sigma_j^x\rangle=(1-t^2)^{d-1}$, $\langle\sigma_i^z\sigma_j^z\rangle=t$, so that
\begin{equation}
\begin{aligned}
E(\gamma)
&=1-(1-t^2)^d,\\
\mathcal E^{(2)}(\gamma)
&=1-\frac13\Big[
2(1-t^2)^d\!+\!(1+t^2)(1-t^2)^{2(d-1)}
\!+t^2
\Big].
\end{aligned}
\label{eq:jastrow_regular_disordered_ED}
\end{equation}
These are the values of a vertex of degree $d$ on a finite tree, Eqs.~\eqref{eq:jastrow_tree_single_ED} and~\eqref{eq:jastrow_tree_two_qubit_ED}.
Above $\gamma_c(d)$, the nonzero field $\xi$ changes the correlations, and the entanglement differs from the tree values although the graph is still locally tree-like.

\begin{figure*}[htbp]
    \centering
    \includegraphics[width=\textwidth]
    {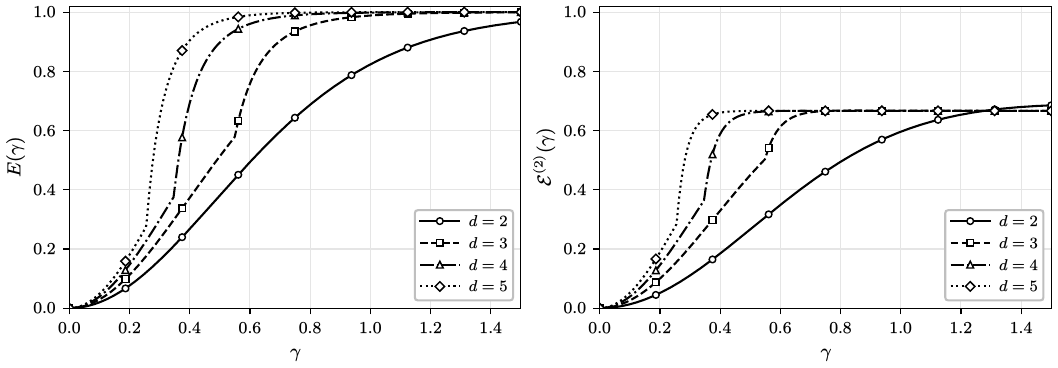}
        \caption{Entanglement Distance $E(\gamma)$ (left) and two-qubit block Entanglement Distance $\mathcal E^{(2)}(\gamma)$ of adjacent vertices (right) for the Jastrow ground state on random $d$-regular graphs in the thermodynamic limit, for $d=2,3,4,5$.}
    \label{fig:jastrow_random_regular_ED}
\end{figure*}

Figure~\ref{fig:jastrow_random_regular_ED} shows the two EDs for different degrees.
For $d=2$ they are smooth, while for $d\geq3$ they are nonanalytic at $\gamma_c(d)$.

\subsection{Entanglement at the Critical Coupling}
\label{subsec:jastrow_critical_entanglement}

Since $\xi$ vanishes continuously at the transition, the entanglement at the critical coupling follows from Eq.~\eqref{eq:jastrow_regular_disordered_ED}.
At $\gamma_c$, one has $\tanh^2\gamma_c=1/(d-1)^2$ and $\operatorname{sech}^2\gamma_c=d(d-2)/(d-1)^2$, and we obtain, for $d\geq3$,
\begin{equation}
\begin{aligned}
E(\gamma_c)
&=1-\operatorname{sech}^{2d}\gamma_c,\\
\mathcal E^{(2)}(\gamma_c)
&=1-\frac13\Big[
2\operatorname{sech}^{2d}\gamma_c
\!+\!(1\!+\!\tanh^2\gamma_c)
\operatorname{sech}^{4(d-1)}\gamma_c\\
&\qquad\quad
+\tanh^2\gamma_c
\Big].
\end{aligned}
\label{eq:jastrow_regular_critical_ED}
\end{equation}
As $d$ increases, the transition moves to smaller $\gamma$ and the critical entanglement decreases.

To find the behavior across the transition, we expand Eq.~\eqref{eq:jastrow_regular_effective_field} for small $\xi$:
\[
[(d-1)t-1]\xi
=
\frac{(d-1)^3t-1}{3}\xi^3
+\mathcal O(\xi^5).
\]
With $t_c=1/(d-1)$, the nonzero solution satisfies
\begin{equation}
\xi^2=
\frac{3}{d-1}(\gamma-\gamma_c)
+\mathcal O\big((\gamma-\gamma_c)^2\big),
\quad \gamma\to\gamma_c^+,
\label{eq:jastrow_regular_critical_field}
\end{equation}
the usual square-root onset of the order parameter.
The correlations in Eq.~\eqref{eq:jastrow_regular_correlations}, however, are even functions of $\xi$, and their first correction is of order $\xi^2\propto\gamma-\gamma_c$.
Both EDs are therefore continuous at the transition, while their first derivatives have a finite jump.

Let $\Delta_c f'=f'(\gamma_c^+)-f'(\gamma_c^-)$ be the jump of the first derivative of $f$ at $\gamma_c$.
Above $\gamma_c$, each correlation in Eq.~\eqref{eq:jastrow_regular_correlations} acquires a correction proportional to $\xi^2$, and therefore to $\gamma-\gamma_c$ by Eq.~\eqref{eq:jastrow_regular_critical_field}.
Expanding to second order in $\xi$ (see Appendix~\ref{app:regular_correlations}), we obtain
\begin{equation}
\Delta_c E'=3d\operatorname{sech}^{2d}\gamma_c
\label{eq:jastrow_regular_single_ED_jump}
\end{equation}
and
\begin{equation}
\begin{aligned}
\Delta_c\mathcal E^{(2)\prime}
=2\bigg[
&d\operatorname{sech}^{2d}\gamma_c
-\operatorname{sech}^{2}\gamma_c\\
&+\frac{d^2-2d+2}{d-1}
\operatorname{sech}^{4(d-1)}\gamma_c
\bigg].
\end{aligned}
\label{eq:jastrow_regular_block_ED_jump}
\end{equation}
Both jumps are positive for every $d\geq3$.
Above $\gamma_c$, the transverse correlations decrease faster than in the disordered phase and increase the slope of both EDs, while the longitudinal correlation $\langle\sigma_i^z\sigma_j^z\rangle$ increases faster and gives the negative term $-2\operatorname{sech}^2\gamma_c$ in Eq.~\eqref{eq:jastrow_regular_block_ED_jump}.
For the block ED, the positivity follows from Bernoulli's inequality applied to $\operatorname{sech}^2\gamma_c=1-1/(d-1)^2$, $\operatorname{sech}^{2(d-1)}\gamma_c\geq1-1/(d-1)$, which gives $d\operatorname{sech}^{2d}\gamma_c-\operatorname{sech}^2\gamma_c\geq\operatorname{sech}^2\gamma_c[d(d-2)/(d-1)-1]>0$.
At the transition, the slope of both EDs increases discontinuously.

\begin{figure}[htbp]
    \centering
    \includegraphics[width=\columnwidth]
    {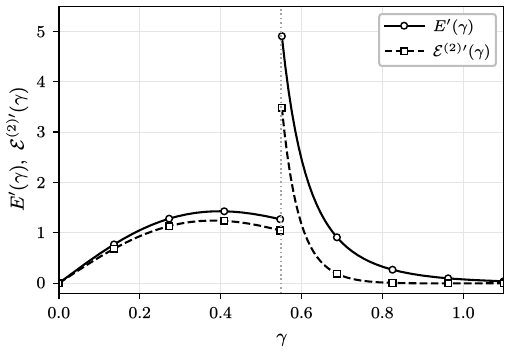}
    \caption{First derivatives of the Entanglement Distance $E(\gamma)$ and of the two-qubit block Entanglement Distance $\mathcal E^{(2)}(\gamma)$ on random $3$-regular graphs in the thermodynamic limit.
    Both have a finite jump at $\gamma_c=\operatorname{arctanh}(1/2)$, given by Eqs.~\eqref{eq:jastrow_regular_single_ED_jump} and~\eqref{eq:jastrow_regular_block_ED_jump}.}
    \label{fig:jastrow_random_regular_derivative_d3}
\end{figure}

Figure~\ref{fig:jastrow_random_regular_derivative_d3} shows the derivatives for $d=3$.

The jumps have a simple classical interpretation.
By Eqs.~\eqref{eq:classical_longitudinal_correlations} and~\eqref{eq:jastrow_transverse_classical_average}, all the quantities entering the two EDs are classical averages of local functions invariant under global spin reversal, like the energy.
They do not depend on the sign of the magnetization and, as shown in Appendix~\ref{app:regular_correlations}, depend on $\xi$ only through $\xi^2$.
In particular, $\langle\sigma_i^z\sigma_j^z\rangle$ is minus the classical energy per edge in units of the coupling, and the jump of its derivative, $3(d-1)\operatorname{sech}^2\gamma_c$, is, up to the factor $\gamma_c^2$, the jump of the specific heat per edge of the Ising model on locally tree-like graphs.
The ED of the Jastrow ground state thus inherits the mean-field discontinuity of the specific heat, and not the square-root onset of the order parameter.
The specific heat also determines the geometry of the family of ground states along $\gamma$.
Since $\partial_\gamma|\Psi_G\rangle=\frac12(F_G-\langle F_G\rangle)|\Psi_G\rangle$, the fidelity susceptibility is
\begin{equation}
\chi_F(\gamma)=
\frac14\operatorname{Var}_\gamma(F_G)
=\frac14\,\partial_\gamma^2\ln Z_G(\gamma),
\label{eq:jastrow_fidelity_susceptibility}
\end{equation}
that is, the classical specific heat divided by $4\gamma^2$ \cite{CastelnovoChamonSherrington2010}.
On random $d$-regular graphs, $\chi_F/M$ jumps at $\gamma_c$ by $\frac38d^2(d-2)/(d-1)$.
The Fubini--Study metric along $\gamma$, measured by $\chi_F$, and along the local directions that define the ED \cite{Cocchiarella2020} are therefore nonanalytic at the same coupling.

For large $d$, Eq.~\eqref{eq:jastrow_regular_critical_ED} gives
\begin{equation}
E(\gamma_c)\sim\frac{1}{d},
\quad
\mathcal E^{(2)}(\gamma_c)\sim\frac{4}{3d},
\label{eq:jastrow_regular_large_degree_ED}
\end{equation}
while the jumps grow as
\begin{equation}
\Delta_c E'\sim3d,
\quad
\Delta_c\mathcal E^{(2)\prime}\sim4d.
\label{eq:jastrow_regular_large_degree_jumps}
\end{equation}
A larger connectivity gives less entanglement at the transition but a larger jump in its slope.
The growth of the jumps comes from the critical coupling, which decreases as $\gamma_c\sim1/d$: in terms of the rescaled coupling $\lambda=(d-1)\gamma$, the jumps tend to the finite values $3$ and $4$.

For any finite graph, the Jastrow state and its entanglement are analytic in $\gamma$, and the jumps appear only in the thermodynamic limit.
If one of the ordered phases is selected instead of the symmetric state, the magnetization adds the term $-\tanh^2(d\xi)$ to the single-site ED, and the jump of its derivative becomes $3d\operatorname{sech}^{2d}\gamma_c-3d^2/(d-1)<0$, so that the ED decreases just above $\gamma_c$.

The same term $\tanh^2(d\xi)$ controls the multipartite entanglement of the symmetric state.
For a pure state, the quantum Fisher information associated with the collective rotation generated by $J_z=\frac12\sum_{i\in V}\sigma_i^z$ is $F_Q=4\operatorname{Var}(J_z)$, and $F_Q>kM$ implies that the state contains entanglement among at least $k+1$ qubits \cite{Hyllus2012,Toth2012}.
For the Jastrow state,
\begin{equation}
F_Q(\gamma)=
\sum_{i,j\in V}
\langle\sigma_i^z\sigma_j^z\rangle
=M\chi(\gamma),
\label{eq:jastrow_fisher_information}
\end{equation}
where $\chi$ is the zero-field magnetic susceptibility per spin of the classical Ising model on $G$, in units of the inverse temperature.
A classical response function thus certifies the multipartite entanglement of the quantum state, and can be obtained from measurements in the computational basis or from dynamic susceptibilities \cite{Hauke2016}.
On a tree, $F_Q=\sum_{i,j}\tanh^{\ell_{ij}}\gamma$ is determined by the distances between the vertices.
On random $d$-regular graphs, summing the tree-like correlations over all distances gives, in the disordered phase,
\begin{equation}
\frac{F_Q(\gamma)}{M}
=
\frac{1+\tanh\gamma}{1-(d-1)\tanh\gamma},
\quad\gamma<\gamma_c,
\label{eq:jastrow_regular_fisher}
\end{equation}
which diverges at $\gamma_c$.
Above $\gamma_c$, the longitudinal correlation of distant vertices tends to $\tanh^2(d\xi)$, and $F_Q/M^2\to\tanh^2(d\xi)$.
The number of entangled qubits certified by $F_Q$ thus grows without bound as $\gamma\to\gamma_c^-$ and is proportional to $M$ in the ordered phase, with the same coefficient $\tanh^2(d\xi)$ that separates the single-site ED of the symmetric and of the ordered states.
The ED, which is determined by the reduced states of one or two qubits, remains instead finite and continuous at the transition.

\subsection{Spectral Gap of the Parent Hamiltonian}
\label{subsec:jastrow_spectral_gap}

The ground-state energy of the parent Hamiltonian in Eq.~\eqref{eq:jastrow_regular_hamiltonian} vanishes for every $\gamma$, and the transition cannot be seen in the energy.
We now show that the nonanalyticity of the ground-state entanglement is accompanied by the closing of the spectral gap at $\gamma_c$.
As for other Rokhsar--Kivelson Hamiltonians \cite{Henley2004,CastelnovoChamonMudryPujol2005}, the spectrum of $H_G(\gamma)$ coincides with that of an auxiliary classical stochastic process, a continuous-time Markov chain on the spin configurations $\mathbf z$.
This process is not the time evolution of the quantum system, but it allows the gap to be bounded with known results on the relaxation of Ising dynamics.
Let $D=\operatorname{diag}\{\psi(\mathbf z)\}$, with $\psi(\mathbf z)=e^{\gamma F_G(\mathbf z)/2}/\sqrt{Z_G(\gamma)}$ the Jastrow amplitudes in Eq.~\eqref{eq:jastrow_partition_representation}.
For the Hamiltonian with single-site flips, the only nonzero off-diagonal elements are $\langle\mathbf z^{(i)}|H_G(\gamma)|\mathbf z\rangle=-h$, so that the matrix $W=-DH_G(\gamma)D^{-1}$ has nonnegative off-diagonal elements
\begin{equation}
W(\mathbf z\to\mathbf z^{(i)})
\equiv
\langle\mathbf z^{(i)}|W|\mathbf z\rangle
=
h\,\frac{\psi(\mathbf z^{(i)})}{\psi(\mathbf z)}
=
h\,e^{-\gamma B_i(\mathbf z)},
\label{eq:jastrow_markov_rates}
\end{equation}
where $B_i\equiv B_{\{i\}}$ and the last equality follows from Eq.~\eqref{eq:jastrow_parent_flip_identity}.
Its columns sum to zero, since $H_G(\gamma)$ is real and symmetric and $H_G(\gamma)|\Psi_G(\gamma)\rangle=0$, so that $\sum_{\mathbf z'}\psi(\mathbf z')\langle\mathbf z'|H_G(\gamma)|\mathbf z\rangle=0$.
A matrix with these two properties generates a Markov chain: $e^{tW}$ has nonnegative elements and columns summing to one for every $t\geq0$, and a probability distribution $p_t(\mathbf z)$ on the configurations evolves as $\dot p_t=Wp_t$.
In this dynamics, each spin $i$ is reversed with rate $h\,e^{-\gamma B_i(\mathbf z)}$, that is, with probability $h\,e^{-\gamma B_i(\mathbf z)}dt$ in a time interval $dt$.
Since $B_i(\mathbf z)=z_i\sum_{j\in N(i)}z_j$,
for $\gamma>0$ the reversal of a spin aligned with
most of its neighbors, $B_i>0$, decreases the Boltzmann
weight by a factor
$e^{\gamma[F_G(\mathbf z^{(i)})-F_G(\mathbf z)]}
=e^{-2\gamma B_i(\mathbf z)}$ and occurs at a small rate,
while a spin misaligned with most of its neighbors,
$B_i<0$, is reversed at a large rate.
The dynamics satisfies detailed balance with respect to the Boltzmann distribution $\psi^2(\mathbf z)$, since $\psi^2(\mathbf z)\,W(\mathbf z\to\mathbf z^{(i)})=h\,\psi(\mathbf z)\psi(\mathbf z^{(i)})$ is symmetric under $\mathbf z\leftrightarrow\mathbf z^{(i)}$, and $\psi^2(\mathbf z)$ is its stationary distribution.
The relation with the quantum problem is $e^{tW}=De^{-tH_G(\gamma)}D^{-1}$: the Markov evolution is the imaginary-time evolution generated by the parent Hamiltonian, written in a different basis.
For the eigenstates $H_G(\gamma)\varphi_n=E_n\varphi_n$, with $0=E_0<E_1\leq\dots$ and $E_1>0$ because the ground state is unique by Eq.~\eqref{eq:jastrow_parent_degeneracy} with $r=M$, one has $W(D\varphi_n)=-E_n\,D\varphi_n$ and $D\varphi_0=\psi^2$.
Expanding any initial distribution in these eigenvectors gives $p_t=\psi^2+\sum_{n\geq1}c_ne^{-E_nt}D\varphi_n$, with coefficients $c_n$ fixed by $p_0$.
Every initial distribution therefore relaxes to $\psi^2(\mathbf z)$, with the slowest rate $\Delta_H=E_1$, and the spectral gap of the parent Hamiltonian is the inverse relaxation time of this dynamics.

The gap can also be written variationally.
Since $H_G(\gamma)$ is real and $\psi(\mathbf z)>0$, it is enough to consider states with real amplitudes, which can always be written as $f(\mathbf z)\psi(\mathbf z)$.
Equation~\eqref{eq:jastrow_parent_flip_identity} gives $(Q_if\psi)(\mathbf z)=e^{-\gamma B_i(\mathbf z)/2}\psi(\mathbf z)[f(\mathbf z)-f(\mathbf z^{(i)})]$, with $Q_i\equiv Q_{\{i\}}$, and by Eq.~\eqref{eq:jastrow_parent_positive} the energy of such a state is
\begin{align}
{}&\langle f\psi|H_G(\gamma)|f\psi\rangle
=\nonumber\\
&\frac12
\sum_{\mathbf z}\psi^2(\mathbf z)
\sum_{i\in V}
W(\mathbf z\to\mathbf z^{(i)})
\left[f(\mathbf z)-f(\mathbf z^{(i)})\right]^2,
\label{eq:jastrow_dirichlet_form}
\end{align}
with the rates in Eq.~\eqref{eq:jastrow_markov_rates}.
The gap $\Delta_H$ is the minimum of Eq.~\eqref{eq:jastrow_dirichlet_form} over the functions $f$ with $\sum_{\mathbf z}\psi^2f=0$ and $\sum_{\mathbf z}\psi^2f^2=1$, that is, over the normalized states orthogonal to $|\Psi_G(\gamma)\rangle$.
The right-hand side of Eq.~\eqref{eq:jastrow_dirichlet_form} is the Dirichlet form of the dynamics.
The same characterization holds for any single-spin-flip dynamics that satisfies detailed balance with respect to $\psi^2(\mathbf z)$: its spectral gap is the minimum of Eq.~\eqref{eq:jastrow_dirichlet_form}, with its own rates in place of $W(\mathbf z\to\mathbf z^{(i)})$, under the same constraints on $f$.

Rigorous bounds on the gap are known for the heat-bath dynamics of the Ising model, in which each spin is updated at unit rate according to its conditional distribution given its neighbors, so that it is reversed with rate $W_{\mathrm{hb}}(\mathbf z\to\mathbf z^{(i)})
=\psi^2(\mathbf z^{(i)})/[\psi^2(\mathbf z)+\psi^2(\mathbf z^{(i)})]=1/(1+e^{2\gamma B_i})$.
This dynamics also satisfies detailed balance with respect to $\psi^2(\mathbf z)$, and we denote by $\Delta_{\mathrm{hb}}$ its spectral gap.
Its rates differ from those in Eq.~\eqref{eq:jastrow_markov_rates} by the factor $2h\cosh(\gamma B_i)$, which lies between $2h$ and $2h\cosh(d\gamma)$ on a graph of maximal degree $d$, since $|B_i|\leq d$.
The two Dirichlet forms therefore differ at most by these factors for every $f$, and since the constraints on $f$ are the same, so do the two gaps \cite{DiaconisSaloffCoste1993},
\begin{equation}
2h\,\Delta_{\mathrm{hb}}
\leq\Delta_H\leq
2h\cosh(d\gamma)\,\Delta_{\mathrm{hb}}.
\end{equation}
For the continuous-time heat-bath dynamics of the ferromagnetic Ising model, Mossel and Sly proved that the spectral gap is bounded away from zero, uniformly in the size, on every graph of maximal degree $d$ with $(d-1)\tanh\gamma<1$ \cite{MosselSly2013}.
The threshold is exactly $\gamma_c(d)$ of Eq.~\eqref{eq:jastrow_regular_critical_point}, and the parent Hamiltonian in Eq.~\eqref{eq:jastrow_regular_hamiltonian} is therefore gapped uniformly in $M$ for $\gamma<\gamma_c$, on any graph of maximal degree $d$.

Above $\gamma_c$, an upper bound on the gap follows from a simple choice of $f$.
For odd $M$, the magnetization $m(\mathbf z)=\sum_{i\in V}z_i$ never vanishes.
Let $|\Psi_+\rangle$ and $|\Psi_-\rangle$ be the components of the Jastrow state with $m>0$ and $m<0$, so that $|\Psi_G\rangle=|\Psi_+\rangle+|\Psi_-\rangle$, and consider $|\Phi\rangle=|\Psi_+\rangle-|\Psi_-\rangle$, with amplitudes $f\psi$ and $f=\operatorname{sgn}m$.
Since $f^2=1$, $|\Phi\rangle$ is normalized, and since $P_X$ maps $|\Psi_+\rangle$ into $|\Psi_-\rangle$, $\langle\Psi_G|\Phi\rangle=\langle\Psi_+|\Psi_+\rangle-\langle\Psi_-|\Psi_-\rangle=0$.
Hence $\Delta_H\leq\langle\Phi|H_G(\gamma)|\Phi\rangle$.
Since a single flip changes $m$ by $\pm2$, only the flips from $m=\pm1$ to $m=\mp1$ change the sign of $m$ and contribute to Eq.~\eqref{eq:jastrow_dirichlet_form}, each with $[f(\mathbf z)-f(\mathbf z^{(i)})]^2=4$.
There are $(M+1)/2$ of them for each configuration with $|m|=1$, and $e^{-\gamma B_i}\leq e^{d\gamma}$, so that
\begin{equation}
\Delta_H\leq
(M+1)\,h\,e^{d\gamma}
\sum_{\mathbf z:\,|m(\mathbf z)|=1}\psi^2(\mathbf z).
\label{eq:jastrow_gap_upper_bound}
\end{equation}
The gap is bounded by the weight of the configurations that separate the two ordered phases.
For $(d-1)\tanh\gamma>1$, the configurations of a random $d$-regular graph with small magnetization have, with high probability, a total weight exponentially small in $M$ \cite{GerschenfeldMontanari2007}, and Eq.~\eqref{eq:jastrow_gap_upper_bound} shows that the gap is exponentially small in $M$ as well.
The nonanalyticity of the ground-state entanglement at $\gamma_c$ thus occurs at a quantum phase transition of the parent Hamiltonian.

The low-energy state $|\Phi\rangle$ has a simple interpretation.
Since $P_X$ commutes with $H_G(\gamma)$ and maps $|\Psi_\pm\rangle$ into $|\Psi_\mp\rangle$, the ground state $|\Psi_G\rangle$ is even and $|\Phi\rangle$ is odd under $P_X$.
Above $\gamma_c$, the lowest state of the odd sector therefore has an energy exponentially small in $M$, and the ground state becomes quasi-degenerate, as at a transition with spontaneous breaking of the spin-reversal symmetry.
The normalized combinations $\sqrt2|\Psi_\pm\rangle=(|\Psi_G\rangle\pm|\Phi\rangle)/\sqrt2$, whose energy expectation values are also exponentially small in $M$, describe the two symmetry-broken phases with opposite magnetizations $\pm\tanh(d\xi)$ in the thermodynamic limit.
The symmetric ground state $|\Psi_G\rangle$ is the
superposition of these two phases, and the difference
between its single-site ED and that of a symmetry-broken
phase, $\tanh^2(d\xi)$, is the contribution of this
GHZ-like superposition.
A perturbation exponentially small in $M$ is enough to select one of the ordered phases and to remove this contribution, together with the extensive quantum Fisher information discussed in Sec.~\ref{subsec:jastrow_critical_entanglement}.

Random regular graphs therefore provide a family of quantum Hamiltonians with exact ground states, in which the dependence of the transition, of the critical entanglement, and of the spectral gap on the connectivity can be obtained analytically.

\section{Conclusions}
\label{sec:conclusions}

We have investigated how the structure of an
interaction graph determines the multipartite
entanglement of graph-based Jastrow states.
These states encode the Ising correlations of the
graph in the amplitudes of the wave function, and
their connection with classical statistical
mechanics allows the Entanglement Distance to be
expressed exactly in terms of classical Ising
partition functions, both for individual qubits
and for arbitrary bipartitions.
In the latter case, the reduced-state purity is a
two-copy partition function in which the copies
interact only along the cut, but the interactions
within each subsystem still contribute, so that
the entanglement of a subsystem is not determined
by the edges crossing its boundary alone.

The resulting expressions reveal how different
structural properties of the graph enter the
entanglement.
For ferromagnetic correlations, the single-site
ED is bounded from below by a degree-dependent
expression, which is saturated if and only if the
vertex does not belong to any cycle.
On trees, the single-site ED therefore depends only
on the vertex degree, while on cactus graphs the
contribution of each cycle through the vertex is
determined exactly by its length, with even and
odd cycles behaving differently for
antiferromagnetic correlations.
At the block level, the entanglement also retains
information about the separation between vertices.
In particular, the two endpoints of an open chain
reach their maximum block ED at a finite coupling,
and the infinite-length and strong-coupling limits
do not commute.
By contrast, the entanglement across a single graph
bridge is independent of the internal structure of
the two subgraphs.

We have also shown that Jastrow states are exact
ground states of a broad family of frustration-free
Hamiltonians, which generally contain noncommuting
interactions.
Different choices of the allowed spin-flip processes
lead to Hamiltonians with different interaction
structures, symmetries, and ground-state
degeneracies, while preserving the same Jastrow
state.
The degeneracy is fixed by the rank over
$\mathbb F_2$ of the allowed spin flips,
independently of the coupling and of the energy
coefficients.

The connection with classical statistical mechanics
finally makes it possible to investigate critical
behavior on random regular graphs.
For degrees $d\geq3$, the onset of classical
ferromagnetic order is reflected in nonanalyticities
of the ground-state entanglement, while no
finite-coupling transition occurs for $d=2$.
For the symmetric Jastrow ground state, both the
ED and the two-qubit block ED remain continuous at
the critical point, but exhibit finite
discontinuities in their first derivatives.
As the degree increases, the critical entanglement
decreases, whereas the discontinuities grow
linearly with $d$, reflecting the shrinking
coupling scale of the transition.
Since all the quantities entering the ED are
local observables invariant under spin reversal,
these discontinuities are the counterpart of the
mean-field jump of the classical specific heat.
On graphs where the specific heat of the classical
model diverges, such as the square lattice, we
therefore expect the derivatives of the ED to
diverge as well.
The quantum Fisher information, given by the
classical susceptibility, diverges at the same
coupling, and above it certifies entanglement
among a number of qubits proportional to $M$.
The same coupling marks a quantum phase transition
of the parent Hamiltonian: through its relation
with a classical single-spin-flip dynamics, the
Hamiltonian is gapped for $\gamma<\gamma_c$ on any
graph of maximal degree $d$, while on random regular
graphs its gap becomes exponentially small in the
system size for $\gamma>\gamma_c$.
The Jastrow state can therefore be prepared
adiabatically from $|+\rangle^{\otimes M}$ for any
$\gamma<\gamma_c$, while above $\gamma_c$ the small
gap reflects the superposition of the two ordered
phases.

These results establish a direct relation between
connectivity, ground-state entanglement, and
criticality for a class of interacting quantum
states that can be treated exactly.
A natural extension concerns signed interactions,
for which the classical Ising model defined by the
Jastrow weights becomes frustrated and the cycle
structure identified here is expected to play a
central role, in analogy with the entanglement
generated by signed Ising dynamics
\cite{DeSimone2027}.

\appendix

\section{Local Correlations on Random Regular Graphs}
\label{app:regular_correlations}

In this appendix, we derive the correlations in
Eq.~\eqref{eq:jastrow_regular_correlations} and the
derivative jumps of the EDs in
Eqs.~\eqref{eq:jastrow_regular_single_ED_jump}
and~\eqref{eq:jastrow_regular_block_ED_jump}.
By Eq.~\eqref{eq:jastrow_transverse_classical_average},
each transverse correlation is the classical average
of a function of the spins in a finite neighborhood
of the selected vertices.
In the thermodynamic limit, the local marginals of the
ferromagnetic Ising measure on random $d$-regular
graphs converge to those of the infinite $d$-regular
tree, given by the symmetric mixture of the two
extremal Gibbs measures
\cite{DemboMontanari2010,MontanariMosselSly2012}.
All the quantities considered below are even
functions of $\xi$, so that the two extremal
measures give the same result, and we consider one
of them.
As discussed in
Sec.~\ref{subsec:jastrow_thermodynamic_limit}, a spin
$z_k$ outside a finite neighborhood, connected to it
by a single edge, has a distribution proportional to
$e^{Kz_k}$, with $K=(d-1)\xi$ and
$\tanh\xi=t\tanh K$, and the spins attached to
different edges are independent.

Summing over such a spin $z_k$, connected to a spin
$z$ of the neighborhood, produces the factor
$2\cosh(\gamma z+K)$.
Using $1\pm\tanh\xi=e^{\pm\xi}/\cosh\xi$, we obtain,
for $z=\pm1$,
\begin{align}
\cosh(\gamma z+K)
={}&\cosh\gamma\cosh K\,(1+zt\tanh K)\\
={}&\frac{\cosh\gamma\cosh K}{\cosh\xi}\,e^{z\xi}.
\label{eq:app_edge_identity}
\end{align}

\textit{Single site.}
For a vertex $i$ with neighbors $j\in N(i)$, the
local weight is
$\prod_{j\in N(i)}e^{\gamma z_iz_j+Kz_j}$.
Reversing $z_i$ cancels the couplings $\gamma z_iz_j$
in the transverse expectation value, so that
\begin{equation}
\langle\sigma_i^x\rangle
=
\frac{2(2\cosh K)^d}
{\sum_{z_i}[2\cosh(\gamma z_i+K)]^d}
=
\frac{\operatorname{sech}^d\gamma\,\cosh^d\xi}
{\cosh(d\xi)},
\end{equation}
where we have used
Eq.~\eqref{eq:app_edge_identity}.

\textit{Adjacent pair.}
For an edge $(i,j)$, the $d-1$ outer neighbors of
$i$ and those of $j$ have distributions proportional
to $e^{Kz}$.
Summing over them with
Eq.~\eqref{eq:app_edge_identity} gives the
effective weight
$e^{\gamma z_iz_j+K(z_i+z_j)}$, with $K=(d-1)\xi$,
up to a constant factor, whose normalization is
\begin{equation}
\sum_{z_i,z_j}e^{\gamma z_iz_j+K(z_i+z_j)}
=4\cosh\gamma
\left[\cosh^2K+t\sinh^2K\right].
\end{equation}
The longitudinal correlation follows directly,
\begin{equation}
\langle\sigma_i^z\sigma_j^z\rangle
=
\frac{t\cosh^2K+\sinh^2K}
{\cosh^2K+t\sinh^2K}.
\end{equation}
For the transverse correlation, reversing both spins
cancels the $2(d-1)$ couplings to the outer neighbors,
while preserving the coupling between $i$ and $j$.
Comparing with the normalization above, we obtain
\begin{equation}
\langle\sigma_i^x\sigma_j^x\rangle
=
\frac{\operatorname{sech}^{2(d-1)}\gamma\,
\cosh^{2(d-1)}\xi}
{\cosh^2K+t\sinh^2K}.
\end{equation}
These expressions coincide with
Eq.~\eqref{eq:jastrow_regular_correlations}.

\textit{Critical discontinuities.}
Close to $\gamma_c$, $\xi$ satisfies
$\xi^2=3(\gamma-\gamma_c)/(d-1)$ for
$\gamma\to\gamma_c^+$ and vanishes below the
transition, see
Eq.~\eqref{eq:jastrow_regular_critical_field}.
Since the terms that do not depend on $\xi$ are
analytic at $\gamma_c$, the derivative jumps follow
from the $\xi^2$ terms alone.
Expanding to second order in $\xi$, we find
\begin{align}
\ln\langle\sigma_i^x\rangle^2
&=-2d\ln\cosh\gamma-d(d-1)\xi^2
+\mathcal O(\xi^4),
\nonumber\\
\ln\langle\sigma_i^x\sigma_j^x\rangle^2
&=-4(d-1)\ln\cosh\gamma
\nonumber\\
&\quad+2(d-1)\left[1-(1+t)(d-1)\right]\xi^2
+\mathcal O(\xi^4),
\nonumber\\
\langle\sigma_i^z\sigma_j^z\rangle
&=t+(1-t^2)(d-1)^2\xi^2+\mathcal O(\xi^4).
\end{align}
At $t_c=\tanh\gamma_c=1/(d-1)$, one has
$(1+t_c)(d-1)=d$ and $1-t_c^2=\operatorname{sech}^2\gamma_c$.
Substituting the critical behavior of $\xi^2$ and
using
$\langle\sigma_i^x\rangle_{\gamma_c}^2=\operatorname{sech}^{2d}\gamma_c$,
$\langle\sigma_i^x\sigma_j^x\rangle_{\gamma_c}^2
=\operatorname{sech}^{4(d-1)}\gamma_c$, and
$\langle\sigma_i^z\sigma_j^z\rangle_{\gamma_c}=t_c$,
we obtain the jumps of the derivatives of the squared
correlations,
\begin{align}
\Delta_c\big(\langle\sigma_i^x\rangle^2\big)'
&=-3d\operatorname{sech}^{2d}\gamma_c,
\nonumber\\
\Delta_c\big(\langle\sigma_i^x\sigma_j^x\rangle^2\big)'
&=-6(d-1)\operatorname{sech}^{4(d-1)}\gamma_c,
\nonumber\\
\Delta_c\big(\langle\sigma_i^z\sigma_j^z\rangle^2\big)'
&=6\operatorname{sech}^2\gamma_c.
\label{eq:jastrow_regular_correlation_jumps}
\end{align}
By Eq.~\eqref{eq:jastrow_regular_ED}, the two EDs are
linear combinations of these squared correlations,
with coefficients analytic at $\gamma_c$, so that
\begin{equation}
\begin{aligned}
\Delta_c E'
={}&-\Delta_c\big(\langle\sigma_i^x\rangle^2\big)',\\
\Delta_c\mathcal E^{(2)\prime}
={}&-\frac13\Big[
2\Delta_c\big(\langle\sigma_i^x\rangle^2\big)'\\
&+(1+t_c^2)\Delta_c\big(\langle\sigma_i^x\sigma_j^x\rangle^2\big)'\\
&+\Delta_c\big(\langle\sigma_i^z\sigma_j^z\rangle^2\big)'
\Big].
\end{aligned}
\label{eq:jastrow_regular_ED_jump_combination}
\end{equation}
Substituting Eq.~\eqref{eq:jastrow_regular_correlation_jumps},
and using $(d-1)(1+t_c^2)=(d^2-2d+2)/(d-1)$, we obtain
Eqs.~\eqref{eq:jastrow_regular_single_ED_jump}
and~\eqref{eq:jastrow_regular_block_ED_jump}.
The jump of the derivative of
$\langle\sigma_i^z\sigma_j^z\rangle$ itself,
$3(d-1)\operatorname{sech}^2\gamma_c$, follows from the
last line of Eq.~\eqref{eq:jastrow_regular_correlation_jumps},
since $\langle\sigma_i^z\sigma_j^z\rangle_{\gamma_c}=t_c$.



\bibliography{references}

\end{document}